\documentclass{article}
\usepackage[utf8]{inputenc}
\usepackage{multicol}
\usepackage[margin=1in]{geometry}
\usepackage{authblk}
\usepackage[utf8]{inputenc}
\usepackage{tabularx}
\usepackage{amsmath,amsthm,amssymb, graphicx, multicol, array}
\usepackage{subcaption} 
\usepackage{booktabs}  
\usepackage{xcolor}

\usepackage[style=numeric-comp,sorting=none]{biblatex}
\usepackage[colorlinks=true,linkcolor=blue,citecolor=blue,urlcolor=blue]{hyperref}

\title{Chiral Interference Controls Spin Transport in Te-Encapsulated Carbon Nanotubes}

\author[1]{Brandon Momanyi}
\affil[1]{Department of Physics and Astronomy, University of California Irvine}
\author[2]{Xiaozheng Fan}
\affil[2]{School of Physics, Henan Normal University, Xinxiang 453007, China}
\author[2]{Yipeng An}
\author[1]{Ruqian Wu\thanks{wur@uci.edu}}%

\date{}

\begin{document}
\maketitle

\vspace{.25in}

\begin{abstract}
We show, using first-principles density functional theory and quantum transport, that spin transport in tellurium-encapsulated chiral carbon nanotubes can be controlled by the relative handedness of two coupled chiral subsystems. Both homochiral and heterochiral configurations generate substantial spin polarization (\(15\!-\!17\%\)), yet with opposite signs: reversing the relative chirality reverses the preferred spin-transport channel while largely preserving the polarization magnitude. We identify this effect as chiral interference. Strong spin–orbit coupling from the helical Te chain, combined with structural chirality and host–guest hybridization, produces pronounced momentum-dependent spin splitting with opposite spin projections at opposite momenta, subject to Kramers degeneracy at the time-reversal-invariant momenta. Quantum-transport calculations for \(p\)-\(i\)-\(p\) junctions reveal bias-tunable spin filtering without magnetic order. These results establish chiral one-dimensional heterostructures as a distinct platform for structure-controlled spin transport in which the sign of the spin polarization is encoded by relative handedness rather than magnetization.

\end{abstract}

\section{Introduction}

Chirality, the geometric property of an object that cannot be superimposed on its mirror image, connects molecular structure with electronic transport. Chirality-induced spin selectivity (CISS) describes the preferential transmission of electrons with one spin orientation through a chiral medium \cite{naaman2015spintronics,naaman2012chiral}. Early experiments established spin-dependent scattering by organized chiral molecular films \cite{ray1999asymmetric}, followed by spin-selective transmission and conduction through double-stranded DNA \cite{gohler2011spin,xie2011spin}. The effect has also been observed in molecular monolayers of helicenes, extending it to aromatic helical conductors \cite{kettner2018chirality}. Beyond transport, the connection between chirality and spin has motivated applications in chemical reactions and molecular recognition \cite{naaman2019chiral}. Experiments have demonstrated enantiospecific adsorption on magnetized substrates \cite{banerjee2018separation} and suppression of hydrogen peroxide formation during water splitting with chiral photoanode coatings \cite{mtangi2017control}. These results motivate the search for structurally controlled chiral materials that combine spin selectivity with useful electrical conductivity.

The microscopic origin of CISS remains under active investigation. Models of electron scattering through helical potentials show how spin-orbit coupling (SOC) can produce spin-dependent transmission \cite{yeganeh2009transport}. Other approaches emphasize orbital filtering and SOC in the substrate or at the molecular interface \cite{gersten2013induced}. The magnitude of the measured polarization, the role of contacts, and the contributions of inelastic processes remain central theoretical questions \cite{evers2022theory}. Inorganic chiral crystals provide complementary systems in which structural symmetry and electronic bands can be defined more directly. Spin-dependent transport has been measured in chiral hybrid perovskites \cite{lu2019spin}, and room-temperature spin polarization extending over ten micrometers has been reported in the chiral disilicides $\mathrm{NbSi_2}$ and $\mathrm{TaSi_2}$ \cite{shiota2021chirality}. Calculations for chiral crystals such as RhSi also identify coupled orbital and spin polarization, with SOC converting orbital polarization into a spin response \cite{yang2025chirality}. These studies establish crystalline chirality as a route to spin control beyond molecular interfaces.

Tellurium is particularly relevant because its helical atomic structure combines chirality with substantial SOC. First-principles studies of trigonal Te and Se predict radial spin textures \cite{hirayama2015weyl}, and spin-resolved photoemission on Te has demonstrated reversal of the spin texture with crystal handedness \cite{sakano2020radial}. Current-induced magnetization has been detected in bulk Te \cite{furukawa2017observation}, while Te nanowire devices exhibit chirality-dependent charge-to-spin conversion whose magnitude can be tuned electrostatically \cite{calavalle2022gate}. Work on the chiral van der Waals crystal InSeI further shows how crystal symmetry and SOC can control spin accumulation in multiple directions \cite{zhou2024higher}. Together, these results motivate exploring how an additional chiral environment modifies the spin response of a Te chain.

\begin{figure}[!htbp]
    \centering
        \includegraphics[width=1\textwidth]{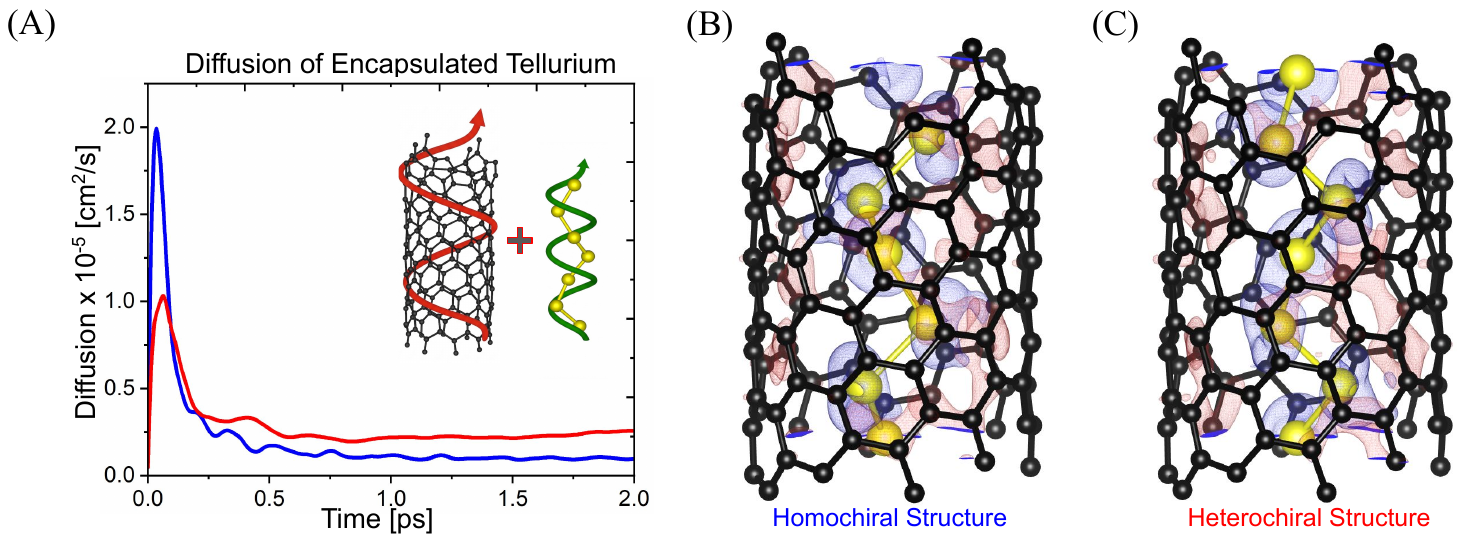}
        
    \caption{Structural and dynamical characteristics of the chiral Te@CNT heterostructures. (a) Time-dependent diffusion coefficient (D(t)) of the encapsulated Te chain obtained from ab initio molecular-dynamics simulations at 300 K for the homochiral (blue) and heterochiral (red) configurations. The inset illustrates the nested helices formed by the chiral CNT host and the encapsulated Te chain. (b,c) Relaxed atomic structures of the (b) homochiral and (c) heterochiral Te@CNT configurations, in which the CNT and Te chain have matching and opposite handedness, respectively. Carbon and Te atoms are shown in black and yellow. The superimposed isosurfaces represent the charge-density difference, $\Delta\rho=\rho_{\mathrm{Te@CNT}}-\rho_{\mathrm{CNT}}-\rho_{\mathrm{Te}}$, at an isovalue of 0.001 ($e/\AA^{-3}$); pink and cyan indicate charge accumulation and depletion, respectively.
 }
    
    \label{fig:te-cnt-structure-dynamics}
\end{figure}

Nanotube encapsulation provides an experimentally established route to such an environment. Atomically resolved studies have identified Te chains inside ultranarrow carbon nanotubes (CNTs) and shown that confinement can select their structure and electronic character \cite{medeiros2017single}. Few-chain and single-chain Te structures have also been isolated using CNT and boron nitride nanotube encapsulation, with Raman measurements indicating weak interaction between a single Te chain and its CNT host \cite{qin2020raman}. Related experiments produced Se double helices inside double-wall CNTs \cite{fujimori2013formation}. These results establish the feasibility of confined chalcogen helices, although they do not by themselves determine the spin response of a given host--guest pair.

A central question is how the relative handedness of two coupled chiral subsystems affects spin transport. Peptide-functionalized CNT networks already provide evidence that competing sources of chirality can alter supramolecular handedness and reverse the sign of the CISS response \cite{rahman2022heterochiral,hossain2024efficient}. Recent theory also predicts chirality-dependent orbital selectivity in bare CNTs through the orbital Edelstein effect, indicating that the nanotube can contribute its own angular-momentum response \cite{gobel2025orbital}. What remains less explored is how matching or opposing the handedness of an atomically defined chiral CNT and an encapsulated elemental helix changes their hybridization and spin-resolved transmission. Te@CNT heterostructures allow this question to be addressed by comparing homochiral and heterochiral configurations within the same host--guest composition.

Here, we introduce one-dimensional chiral heterostructures composed of chiral carbon nanotubes encapsulating helically ordered tellurium as a novel platform for dual-chirality control. Our study uncovers the emergent physics of chiral cooperation between nested electronic systems. Using density functional theory and quantum transport calculations, we demonstrate that spin-selective transport is strongly governed by the relative handedness between the nanotube host and the embedded atomic chain. Both homochiral and heterochiral alignments produce substantial spin polarization (15–17\%), but with opposite signs, demonstrating chirality-controlled reversal of the spin current. We refer to this cooperative or competing response of the two chiral subsystems as chiral interference. This magnitude of spin filtering scales with the intrinsic spin–orbit coupling of the guest chain and remains highly tunable via selective doping of either subsystem. By establishing a cooperative mechanism for spin transport, these results provide a design principle for engineering spin-polarized currents through the precise spatial arrangement of multiple chiral degrees of freedom in 1D inorganic nanostructures.

\section{Methods}

We employ a chiral (4,8) carbon nanotube as the host structure. The absence of inversion and mirror symmetries in this nanotube permits SOC-induced spin splitting at generic wave vectors, although time-reversal symmetry preserves Kramers degeneracy at the time-reversal-invariant momenta. The chiral heterostructures are constructed by encapsulating a helical tellurium chain within the CNT as shown in \autoref{fig:te-cnt-structure-dynamics} (a). A vacuum separation of 10 \AA{} between periodic images is introduced in the transverse directions to minimize spurious inter-CNT interactions. Tellurium is selected as the guest element due to its exceptionally strong intrinsic spin-orbit coupling and its natural tendency to form stable 1D helical chains that mirror the host's symmetry. This heavy-atom guest provides the necessary relativistic effects to convert the heterostructure's geometric chirality into robust spin-polarized states. To ensure structural commensurability, the length of the axial supercell is chosen to accommodate the periodicities of both the CNT and the Te chain, producing an optimized lattice parameter of approximately ($\sim$15 \AA). Geometric relaxations were performed within DFT using the Vienna Ab Initio Simulation Package (VASP) \cite{kresse1996efficient}, employing the Perdew–Burke–Ernzerhof (PBE) functional \cite{perdew1996generalized} with van der Waals corrections \cite{grimme2010consistent}
, until the total-energy change and atomic forces were below \(10^{-5}\) eV and \(0.01\) eV/\AA, respectively. Crucially, spin-orbit coupling is self-consistently included to capture the spin-dependent electronic states emergent from the interplay between structural chirality and the heavy-element Te guest.

\section{Results}

\subsection{Structural Stability}

The energetic and dynamical viability of the encapsulated heterostructures is assessed using several criteria. The encapsulation energy is defined as ($E_{\mathrm{enc}}=E_{\mathrm{Te@CNT}}-E_{\mathrm{CNT}}-E_{\mathrm{Te}}$), where the isolated CNT and Te chain are evaluated using the same supercell and computational settings as the heterostructure. The calculated values are negative for the homochiral ((-0.711) eV/cell) and heterochiral ((-0.688) eV/cell) configurations, indicating that encapsulation is energetically favorable relative to the separated constituents. The homochiral configuration is lower in energy by 23 meV/cell, suggesting a modest energetic preference for matching host–guest handedness. However, because this difference is comparable to the thermal energy at room temperature, both configurations may be experimentally accessible in a reasonable condition. Ab initio molecular-dynamics (AIMD) simulations at 300 K further show that the structures remain intact throughout the simulated timescale, with no bond break, irreversible deformation, or appreciable axial migration of the Te chain \autoref{fig:te-cnt-structure-dynamics} (a). After structural relaxation, the CNT framework remains nearly undistorted, consistent with the mechanical rigidity of its carbon lattice. The minimum Te–C separation is (3.161) \AA, intermediate between the sums of the corresponding covalent and van der Waals radii. Together with the negative encapsulation energies, this separation indicates an appreciable noncovalent host–guest interaction that enables electronic coupling while largely preserving the structural identities of the CNT and Te chain.

\subsection{Electronic Structure}

\begin{figure}[!htbp]
    \centering
        \includegraphics[width=\textwidth]{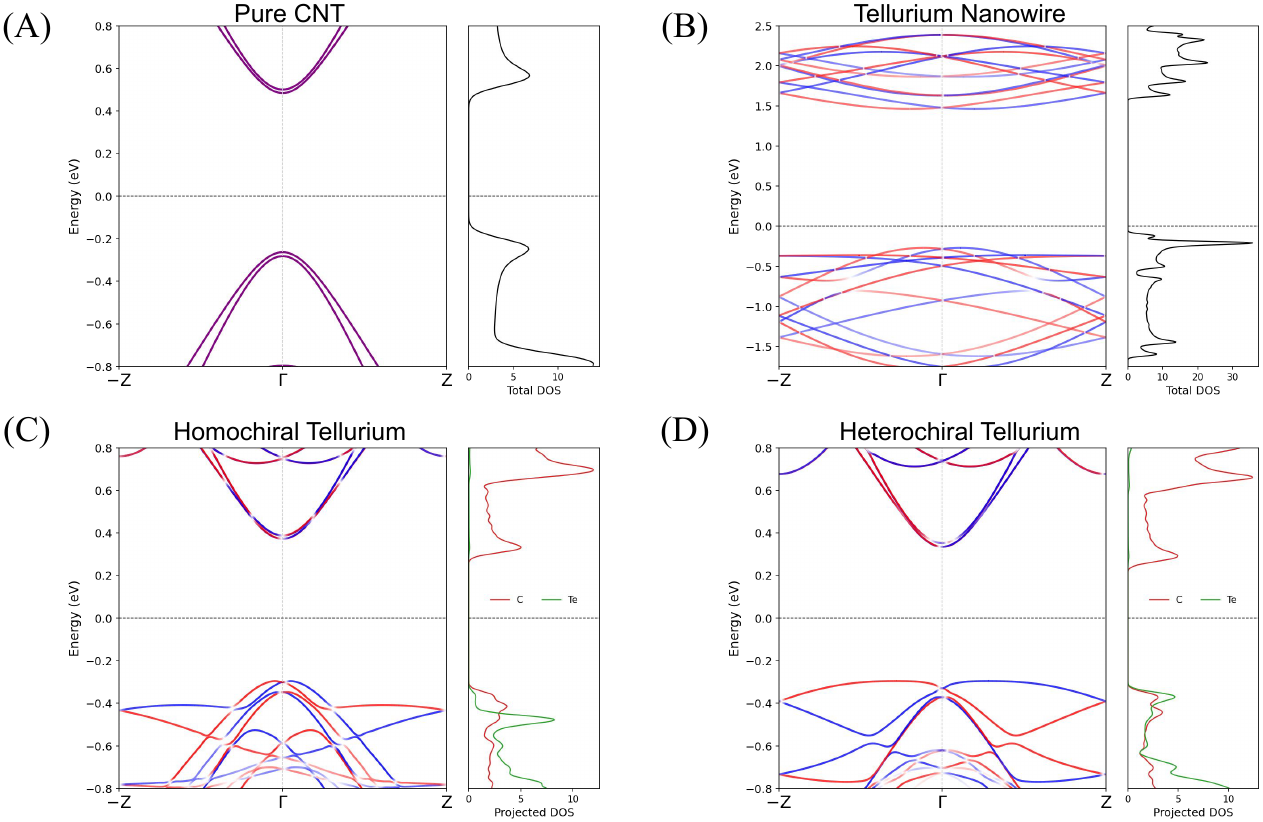}
        
    \caption{Spin-projected electronic band structures and corresponding densities of states (DOS) of the isolated constituents and the chiral Te@CNT heterostructures. In each panel, the band structure is shown on the left and the DOS on the right. Red and blue band curves distinguish opposite spin projections. Black curves in (a,c) show the total DOS; red and green curves in (b,d) show the C and Te-projected DOS, respectively. (a) Pristine (4,8) CNT, whose spin-projected bands nearly overlap around the band gap. (b) Isolated helical Te nanowire, showing a wider gap than the pristine CNT and spin-split bands. (c) Homochiral Te@CNT, with matching handedness of the CNT host and Te helix. (d) Heterochiral Te@CNT, with opposite host and guest handedness.
}

    \label{fig:spinprojections}
\end{figure}

In our calculations, pristine (4,8) CNTs exhibit nearly overlapping spin-projected bands \autoref{fig:spinprojections} (a), with a calculated band gap of 0.8 eV. This near-overlap should not be interpreted as strictly vanishing CNT SOC: spin--orbit splitting has been measured in clean CNT quantum dots \cite{kuemmeth2008coupling}. In contrast, the isolated helical Te nanowire has a calculated gap of 1.75 eV \autoref{fig:spinprojections} (b). The increased gap relative to bulk Te (approximately 0.35 eV) is consistent with the confinement-induced gap widening reported for few-chain and single-chain Te structures \cite{qin2020raman}. The Te chain displays pronounced momentum-dependent spin splitting driven by the combination of Te SOC and its helical structure. Calculations of isolated Te chains likewise predict strong spin splitting that depends on strain and structural distortion \cite{han2020giant}.

Upon encapsulation, the projected band structures \autoref{fig:spinprojections} (c) and (d) reveal that the SOC-induced splitting is not only preserved but effectively "imprinted" onto the heterostructure's valence manifold through interfacial hybridization. This result is of fundamental importance: it demonstrates that the Te@CNT system transcends being a mere host-guest composite, instead realizing a unified quantum regime where the robust atomic SOC of the guest is coherently coupled to the structural chirality of the host. Such a configuration enables large, intrinsic spin polarization at room temperature without the requirement of magnetic order or external fields, overcoming the primary bottleneck of organic spintronics. By utilizing the CNT as a symmetry-breaking template that also provides mechanical and chemical shielding, this architecture establishes a scalable strategy for protecting fragile chiral states. These findings suggest that the Te@CNT heterostructure can serve as a high-performance, non-magnetic spin filter, offering a blueprint for a new class of 1D quantum materials where spin-momentum locking is protected by crystalline encapsulation.

A fundamental finding of our DFT analysis is that the relative handedness between the CNT host and the Te guest governs the orbital hybridization at the Fermi level, dictating the nature of the resulting spin texture. When the chiralities are aligned (homochiral), the element-projected density of states \autoref{fig:spinprojections} (c,d) reveals that the valence band edge remains dominated by CNT \(\pi \)-states, with Te orbitals contributing only through weak interfacial hybridization. In this configuration, the guest-derived SOC acts as a perturbative proximity effect, inducing a Rashba-like splitting characterized by traditional spin–momentum locking localized near the high-symmetry points. This regime represents a "templated" spin state where the host lattice maintains its electronic identity while inheriting a spin-dependent energy shift.

In striking contrast, when the chiralities are opposed (heterochiral), the element-projected density of states \autoref{fig:spinprojections} (c,d) reveals a significant transfer of spectral weight from the host to the Te-derived orbitals at the valence band maximum. This shift marks a transition from a proximity-induced effect to an intrinsic SOC regime, where the charge carriers reside primarily within the heavy-element helical potential. The resulting spin splitting is not only significantly larger in magnitude but also nearly uniform across the entire Brillouin zone, a hallmark of robust Chirality-Induced Spin Selectivity. This "chiral interference" suggests that the relative orientation of the nested helical potentials can be used as a quantum switch to tune the system between a perturbative spin-orbit coupled semiconductor and an intrinsic, high-efficiency spin filter.

This transition originates from chirality-dependent band alignment and symmetry filtering rather than strong chemical bonding or structural distortion. Charge density difference calculations \autoref{fig:te-cnt-structure-dynamics} (b,c) reveal minimal electronic redistribution, confirming that the host–guest interaction resides in the weak-coupling regime. For aligned chiralities, a subtle charge transfer occurs from the Te chain to the CNT, with the Bader charge on each Te atom shifting by 0.215e. In contrast, heterochiral alignment reverses the direction of this dipole, resulting in a Te Bader charge transfer of 0.208e. Despite these distinct electronic signatures, the total energy variation between configurations is only 23 meV per unit cell. In this limit, the resulting spin splitting is governed primarily by the orbital symmetry and phase matching of the frontier states rather than by brute hybridization strength. This energetic proximity suggests that switching between chirality configurations may be experimentally accessible via external stimuli. Combined with the room-temperature stability confirmed by AIMD simulations, our results establish Te@CNT as a platform where relative chirality serves as an active degree of freedom for engineering spin polarization and spin–momentum locking, enabling nonmagnetic, structure-controlled spintronic functionality in one-dimensional heterostructures.

The host dependence is important when comparing with previous calculations. Han et al. reported strong Rashba splitting for Te chains confined in BN nanotubes but no Rashba splitting in the Te@CNT structures they considered \cite{han2022confined}. Their study used armchair and zigzag hosts, whereas the present work compares the two relative handednesses of a Te helix inside a chiral (4,8) CNT. The different host symmetry, band alignment, and relaxed chain geometry should therefore be considered when comparing the results; spin splitting cannot be assumed to be a universal consequence of Te encapsulation.

\subsection{Spin-Dependent Transport}

\begin{figure}[!htbp]
    \centering
        \includegraphics[width=.8\textwidth]{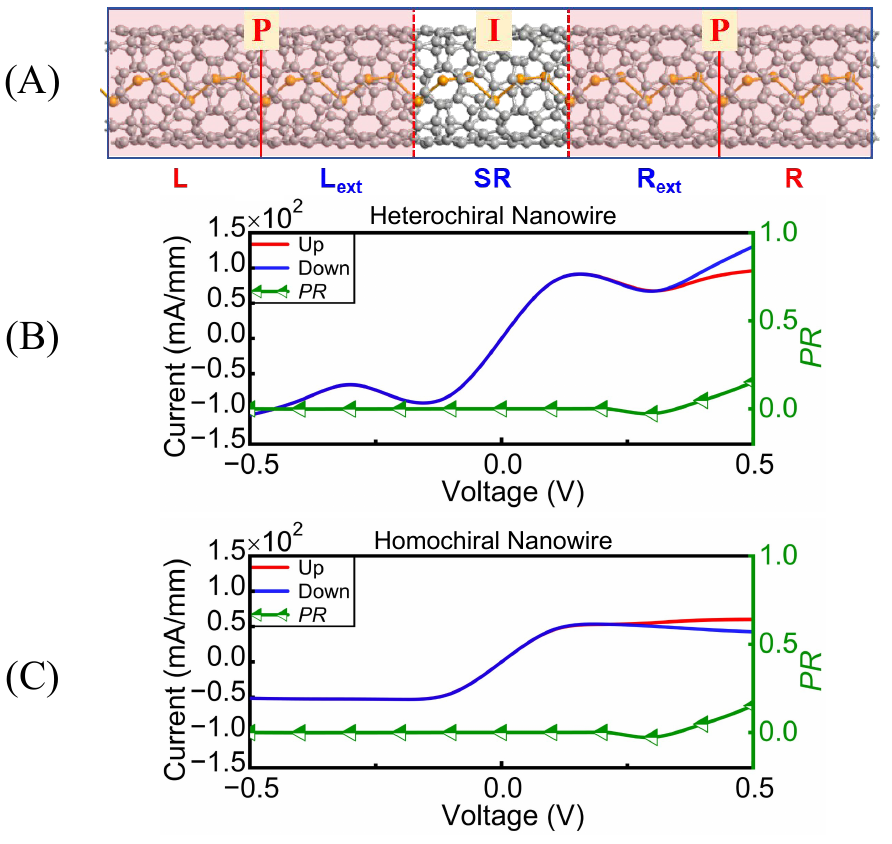}
        
    \caption{(a) Atomic model schematic of the pip-junction comprised of the carbon nanotube with heterochiral tellurium nanowire in the center. L/R denote left/right electrodes, $L_{ext}/R_{ext}$ indicate left/right electrode extensions, and SR marks the central scattering region. (b) Calculated current–voltage (IV) characteristics of carbon nanotube with heterochiral tellurium nanowire-based p-i-p devices with a doping concentration of $1 \times 10^{19}\ cm^{-3}$ and a central scattering region of 1 nm. The results demonstrate spin-polarized transport under forward bias, exhibiting a spin polarization ratio of 15.21\% at 0.5 V. (c) The same calculation for a carbon nanotube containing a homochiral tellurium nanowire.
 }
    
    \label{fig:te-cnt-pip-transport}
\end{figure}

To appreciate the performance of Te@CNT for a CISS device, we directly calculated its spin-polarized current-voltage profiles with a small hole doping density of
$3 \times 10^{12}\,\mathrm{cm^{-2}}$ (equivalent to a bulk concentration of
$1 \times 10^{19}\,\mathrm{cm^{-3}}$).  The
semi-infinite left (L) and right (R) electrodes are modeled as uniformly
p-doped CNT supercells. A heterochiral or homochiral tellurium nanowire is added to the scattering center. \autoref{fig:te-cnt-pip-transport} (a) schematically depicts the \textit{pip}-junction,
comprising L/R electrodes, electrode extensions ($\sim 1$~nm), and a central
scattering region ($\sim 1$~nm). Red shading identifies all p-doped components.
The spin-resolved currents through the \textit{pip}-junction are calculated
using the expression \cite{buttiker1985generalized}
\begin{equation}
I_{\sigma}(V_b) = \frac{e}{h}
\int_{\mu_L}^{\mu_R} T^{\sigma}(E,V_b)
\left[ f_L(E - \mu_L) - f_R(E - \mu_R) \right] \, dE ,
\label{eq:current}
\end{equation}

where $\sigma$ represents the spin-up and spin-down states, $e$ is the electron
charge, and $h$ is Planck’s constant. $T^{\sigma}(E,V_b)$ is the spin-resolved
transmission coefficient.
\begin{equation}
f_{L(R)} =
\left\{
1 + \exp \left[
\frac{E - \mu_{L(R)}}{k_B T_{L(R)}}
\right]
\right\}^{-1},
\end{equation}
is the Fermi-Dirac distribution function of the L(R) electrode with chemical potential $\mu_{L(R)}$ and the temperature $T_{L(R)}$.

\autoref{fig:te-cnt-pip-transport} (b) shows the current–voltage ($I$–$V$) characteristics of the \textit{pip}-junction. A clear spin-resolved current bifurcation appears at a bias of 0.4 V, where the spin-down current ($I_{\downarrow}$) exceeds the spin-up component ($I_{\uparrow}$). The spin polarization ratio, defined as $PR = |(I_{\downarrow} - I_{\uparrow})/(I_{\downarrow} + I_{\uparrow})| \times 100\%$, increases monotonically with the bias voltage.

At zero bias, hole doping shifts the Fermi level into the valence-band manifold, giving the electrodes metallic character. At low bias (\(|V_b|\lesssim 0.3\) V), the bias window samples primarily the valence-band states, and the spin-up and spin-down currents remain nearly identical. With increasing bias, the transmission spectrum evolves and the competition between the widening bias window and the bias-dependent transmission gives rise to a region of negative differential resistance. At higher positive bias (\(V_b\gtrsim0.3\) V), pronounced transmission features enter the bias window and the two spin channels become increasingly inequivalent. At \(V_b=0.5\) V, the spin-resolved transmission spectra show a larger transmission for the spin-down channel, accounting for the larger spin-down current in the heterochiral device \autoref{fig:te-cnt-pip-transport} (b).

Remarkably, reversing the relative chirality reverses the spin selectivity. For the homochiral Te@CNT junction \autoref{fig:te-cnt-pip-transport} (c), the spin-up transmission becomes larger than the spin-down transmission at positive bias, producing a correspondingly larger spin-up current. At \(0.5\) V, the spin polarization reaches approximately \(17.18\%\), comparable in magnitude to that of the heterochiral junction but with the opposite sign. Thus, changing the relative handedness of the Te chain and CNT reverses the preferred spin-transport channel without substantially reducing the magnitude of the spin polarization, providing a direct manifestation of chiral interference in spin transport.

To elucidate the microscopic transport pathways in the \(p\)-\(i\)-\(p\) junction, we analyze the local current distribution at the dominant transmission peak (\(E=0.12\) eV) under a bias of \(0.5\) V. The local currents are interpreted within the coherent quantum-transport framework used in first-principles studies of nanoscale junctions and CNT devices \cite{brandbyge2002density,kim2008carbon}. For the heterochiral structure, the current is concentrated predominantly along the helical Te–Te backbone, identifying the encapsulated Te chain as the primary conduction channel, consistent with the bands and density of states in \autoref{fig:spinprojections} (b,d). A weaker but clearly discernible pathway also extends along the CNT wall through its delocalized \(\pi\) states. The transport therefore exhibits a dual-channel character, with the chiral Te core carrying the dominant current and the surrounding CNT providing an auxiliary conduction pathway.

This current distribution is consistent with the electronic structure near the transport window. The helical Te chain combines strong spin–orbit coupling with broken chiral symmetry, producing momentum-dependent spin splitting and spin-dependent transmission without magnetic order. The CNT states hybridize with the Te-derived states and provide an additional chirality dependent transport channel. Consequently, the relative handedness of the two coupled subsystems modifies the spin-resolved transmission and ultimately reverses the preferred spin channel between homochiral and heterochiral configurations. The present calculations describe spin selectivity within a coherent quantum-transport regime. A related first-principles DFT--NEGF study of carbon helices contacted by gold electrodes found spin polarization that changes sign with molecular handedness and current direction \cite{naskar2023chiral}. This provides a useful comparison with the relative-chirality control considered here. Molecular CISS also involves contact and inelastic effects that are not resolved by a coherent calculation alone \cite{evers2022theory}. These results establish chiral interference between the Te core and CNT host as a mechanism for controlling both the magnitude and sign of spin polarization in one-dimensional inorganic heterostructures.

\section{Conclusion}

We demonstrate that relative chirality provides a direct control knob for spin transport in one-dimensional Te@CNT heterostructures. Both homochiral and heterochiral configurations generate substantial spin polarization, reaching \(15\!-\!17\%\) at \(0.5\) V, yet with opposite signs. Reversing the relative handedness of the Te helix and CNT therefore reverses the preferred spin channel without sacrificing the magnitude of the spin polarization. This striking response identifies chiral interference between coupled host and guest structures as a mechanism for controlling spin transport without magnetic order.

The underlying physics originates from the combination of the strong spin–orbit coupling of Te, helical structural symmetry, and chirality-dependent hybridization with the CNT. The Te chain generates pronounced momentum-dependent spin splitting and spin–momentum locking, while the CNT provides a second chiral electronic environment that reshapes the spin-resolved transmission. Quantum-transport calculations show that this momentum-space spin texture survives into a realistic \(p\)-\(i\)-\(p\) junction and produces a large, bias-tunable spin current. Thus, chirality controls not only how much spin polarization is generated, but also which spin is transmitted.

More broadly, our results connect CISS to the rapidly developing concept of momentum-space spin engineering. Altermagnets provide a distinct example of momentum-dependent spin splitting in a state with compensated magnetic order \cite{smejkal2022beyond}, and calculations have proposed efficient spin-current generation from such bands \cite{gonzalez2021efficient}. Here, the spin splitting instead arises from SOC in a nonmagnetic chiral structure. One-dimensional systems provide a particularly natural setting for exploiting this physics, because electronic propagation is constrained primarily to the two directions \(+k\) and \(-k\), allowing momentum-resolved spin textures to translate directly into direction-dependent spin transport. Chiral 1D heterostructures therefore offer a nonmagnetic, structurally programmable counterpart to the momentum-space spin functionality now being explored in altermagnets, opening a broader route toward spintronics based on symmetry rather than magnetization.

\section{Acknowledgment}
This work was funded by the UC Irvine MRSEC, Center for Complex and Active Materials, under National Science Foundation award DMR-2011967.

\setlength{\bibitemsep}{2pt}
\printbibliography

\end{document}